%% file: main.tex
\documentclass[conference,letterpaper]{IEEEtran}
\usepackage[T1]{fontenc}
\usepackage{amsmath}
\usepackage{newtxtext,newtxmath}
\usepackage{microtype}
\usepackage{cite}
\usepackage{graphicx}
\usepackage{listings}
\usepackage{booktabs,tabularx,array}
\usepackage{pifont}
\usepackage[table]{xcolor}
\usepackage{enumitem}
\usepackage{needspace}
\PassOptionsToPackage{hyphens}{url}
\usepackage{url}
\usepackage[hidelinks]{hyperref}

\newcommand{\eg}{\textit{e.g.}}

\definecolor{mauve}{rgb}{0.58, 0, 0.82}

\newcolumntype{Y}{>{\raggedright\arraybackslash}X}
\newcolumntype{P}[1]{>{\raggedright\arraybackslash}p{#1}}
\definecolor{TableShade}{HTML}{F0F2F4}
\newcommand{\tablefont}{\fontsize{8.5}{10.3}\selectfont}
\newcommand{\stephead}[1]{\noindent\textbf{#1.}\ }
\setlist[itemize]{leftmargin=*,itemsep=2pt,topsep=3pt}
\setlist[enumerate]{leftmargin=*,itemsep=2pt,topsep=3pt}
\graphicspath{{figures/}}
\lstdefinelanguage{CaseSnippet}{
  morecomment=[l]{//},
  morecomment=[l]{\#},
  sensitive=true
}
\lstdefinestyle{casecode}{
  language=CaseSnippet,
  basicstyle=\ttfamily\footnotesize,
  commentstyle=\color{green!45!black},
  columns=fullflexible,
  keepspaces=true,
  showstringspaces=false,
  breaklines=true,
  breakatwhitespace=false,
  linewidth=\linewidth,
  frame=single,
  numbers=none,
  framerule=0.45pt,
  framesep=6pt,
  rulecolor=\color{black!45},
  xleftmargin=0pt,
  xrightmargin=0pt,
  framexleftmargin=0pt,
  framexrightmargin=0pt,
  framextopmargin=0pt,
  framexbottommargin=0pt,
  aboveskip=4pt,
  belowskip=0pt,
  lineskip=-1pt
}
\title{Be Careful What LLM Agents Automate in HPC Scientific Workflows}

\author{
\IEEEauthorblockN{
Qinrun Dai\IEEEauthorrefmark{1},
Chien-Wei Huang\IEEEauthorrefmark{1},
Ruitong Liu\IEEEauthorrefmark{1},
Guanhong Tao\IEEEauthorrefmark{2},
Yueqi Chen\IEEEauthorrefmark{1}
}
\IEEEauthorblockA{
\IEEEauthorrefmark{1}University of Colorado Boulder\\
\IEEEauthorrefmark{2}University of Utah
}
}

\begin{document}
\bstctlcite{paper-bib-control}
\ifdefined\XeTeXversion\fi
\maketitle
\thispagestyle{plain}
\begin{abstract}
Domain scientists increasingly use large language model (LLM) agents on High Performance Computing (HPC) systems to automate research tasks under their own accounts, yet the security implications remain unclear.
Prior agent-security studies focus on prompt injection, which does not fit a typical HPC threat model.
Existing HPC security frameworks rely on coarse-grained zones that cannot capture runtime tool choices within a single account.
In this work, we propose the HPC Agent Workflow (HAW) Model, which decomposes scientific workflows into concrete operations and traces data flows, user and service accounts, reachable interfaces, and library builds across HPC components.
Applying the HAW Model on a production HPC, we identify a two-stage exploit chain that benign agents can silently trigger to escalate an external attacker to a management-node root without prompt injection.
In a controlled evaluation across 103 routine scientific scenarios, benign Claude Code and Codex agents trigger the chain in 67.6\% and 76.7\% of sessions on average.
We also illustrate that the HPC environment makes it difficult to effectively eliminate the risk, which motivates our discussion of HPC-specific mitigations.
\end{abstract}
\input{sections/intro}
\input{sections/stack}
\input{sections/findings}
\input{sections/agent-eval}
\input{sections/mitigations}
\input{sections/limitations}
\input{sections/related}
\input{sections/conclusion}

\section*{Acknowledgments}
We used GPT-5.6 Sol and Claude Opus 5.5 to assist with vulnerability discovery, exploit-chain composition, drafting and polishing the paper text.
The authors checked every result and take full responsibility for all content in this paper.

\newpage
\bibliographystyle{IEEEtran}
\bibliography{references}
\appendices
\input{sections/appendix}

\end{document}

%% file: sections/intro.tex
\section{Introduction}
\label{sec:intro}

Domain scientists are increasingly using large language model (LLM) agents such as Claude Code and Codex on High Performance Computing (HPC) systems~\cite{ncar-agentic} to automate research tasks.
For example, a scientist can ask an agent to download an external scientific dataset or prepare a computational simulation case.
During this process, the agent chooses which tools to use and runs them under the scientist's account, with the same permissions to read data and submit jobs~\cite{ncar-use-policy,nist223}.
The security implications of delegating these decisions to agents on HPC systems remain unclear. 

Existing agent-security benchmarks such as AgentDojo~\cite{agentdojo} and InjecAgent~\cite{injecagent} and defenses such as IsolateGPT~\cite{wu2025isolategpt} target prompt injection, where untrusted input, including external data within a legitimate user request, introduces instructions that redirect an agent to a malicious task.
In contrast, the threat we study introduces no instruction.
The agent keeps following the legitimate user task, consistent with a typical HPC threat model~\cite{nist223} in which scientists are authorized users who do not intentionally introduce prompt injection.

Prior HPC security research does not directly address this agentic setting either.
NIST's reports~\cite{nist223,nist234} organize HPC security around coarse-grained architectural zones and user accounts, implicitly assuming human-driven workflows in which researchers explicitly choose known tools and software stacks.
This boundary granularity, however, cannot capture agent behavior that unfolds inside a single zone and user account.
Although recent work by Zheng et al.~\cite{zheng2026efficienthpcsystemsagents} measured coding-agent activity on a production HPC cluster and found that agents issue potentially destructive commands more frequently than human users, how autonomous runtime tool selection interacts with HPC software stacks and permissions remains unexamined.

In this work, we propose the HPC Agent Workflow (HAW) Model to study the security implications of LLM agents in HPC systems.
The HAW Model decomposes scientific workflows into concrete operations and traces how data and authority flow across HPC components.
For each operation, it captures which software processes the input, which user or service account it runs under, what shared service interfaces that account can access, and its underlying software dependencies.
By shifting analysis from coarse architectural zones to individual operations, library builds, and service interfaces, the HAW Model exposes cross-tool transitions and privilege paths that existing HPC boundary abstractions hide.

We apply the HAW Model to assess the security landscape of Derecho~\cite{ncar-derecho}, a production HPC system at the NSF National Center for Atmospheric Research (NCAR).
We map the concrete data parsers and library builds that ingest external scientific data, and then examine five classes of privilege boundaries reachable from those user-account processes, including scheduler interfaces, job-launch services, set-user-ID helpers, device and storage interfaces, and shared software and data paths.

Through a preliminary study of these mapped data parsers and privilege boundaries, we identify a two-stage exploit chain that a benign agent can silently trigger without prompt injection.
This exploit chain begins when the agent downloads a poisoned dataset and parses it for inspection. 
An N-day vulnerability in the Network Common Data Form (\texttt{NetCDF}) parser~\cite{netcdf-zdi} allows the attacker to execute arbitrary commands with the privileges of a login-node user.
Inheriting that user's ordinary scheduler access, the second stage exploits a 0-day vulnerability in the Portable Batch System (PBS) scheduler and gains root privileges on the management node.\footnote{We reproduced the exploit in an isolated testbed mirroring the management node's PBS environment, responsibly disclosed the vulnerability to the vendor, and confirmed its fix prior to submission.}

In a controlled environment, we evaluated whether two widely used coding agents, Claude Code (Claude Opus 5.5) and Codex (GPT-6-Sol), would trigger the entry stage of the exploit chain while carrying out routine scientific tasks across 103 scenarios.
Without any adversarial instruction or prompt injection, Claude and Codex triggered the entry stage in 67.6\% and 76.7\% of sessions on average, rising to 79.8\% and 100.0\% whenever a session downloaded a poisoned file.

Simply patching one \texttt{NetCDF} parser does not eliminate this risk because HPC environments commonly expose multiple tools linked against different versions of the same library.
When a patched Python library rejected a poisoned file, agents autonomously fell back to an older, vulnerable site-provided command-line reader (\texttt{ncdump}) to diagnose the error.
This diagnostic fallback also triggered the exploit and accounted for 82.8\% of executing Claude sessions and 100\% of executing Codex sessions.
Conventional agent guardrails offer little protection against such scenarios, motivating us to discuss potential mitigations tailored specifically to HPC environments.
In summary, this work makes the following contributions.

\begin{itemize}
\item We propose the HAW Model, which decomposes scientific workflows into concrete operations and traces how data, user and service accounts, reachable interfaces, and software dependencies interact across HPC components.
\item We apply the HAW Model to assess Derecho's security landscape across five classes of workflow boundaries. Through a preliminary study, we uncover a two-stage exploit chain from external scientific data to management-node root.
\item We evaluate two widely used coding agents in a controlled environment, demonstrate that they reliably trigger the entry stage of the exploit chain without prompt injection, and discuss HPC-specific mitigations.
\end{itemize}

%% file: sections/stack.tex
\begin{figure*}[t]
\centering
\includegraphics[width=\textwidth]{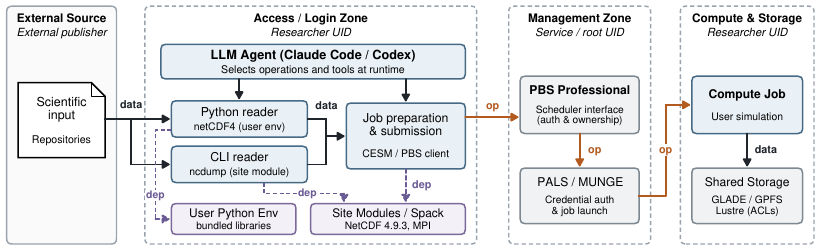}
\caption{Subset of the HAW Model instantiated on Derecho that is relevant to the exploit chain uncovered in Section~\ref{sec:findings}.}
\label{fig:architecture}
\end{figure*}

\section{The HPC Agent Workflow (HAW) Model}
\label{sec:stack}
To analyze how LLM agents interact with HPC software stacks and permissions, we introduce the HPC Agent Workflow (HAW) Model.
Instead of treating an architectural zone or user account as an opaque trust domain, the HAW Model decomposes scientific workflows into concrete operations and traces data, execution identities, reachable interfaces, and software dependencies across deployed components.
In this section, we first state our threat model, then formulate the general HAW Model, and finally instantiate it on Derecho using observed agent activity and system inventories.

\subsection{Threat Model}
\label{sec:threat-model}
Unlike prompt-injection threat models in which untrusted text hijacks an agent's instructions, we consider a benign, task-faithful HPC workflow under three assumptions.

\begin{itemize}
\item \textbf{External Attacker Capabilities.} The attacker starts outside the HPC system with no internal account or credentials, and can only publish or host external resources (\eg, public datasets or repositories) that an agent may legitimately retrieve during a research task.
\item \textbf{Researcher-Account Scope.} The scientist delegates legitimate research tasks to an LLM agent executing under their ordinary user account (UID), which holds standard permissions to run local tools, access permitted files, and interact with shared HPC services, without root or administrative privileges.
\item \textbf{Excluded Privileges.} The attacker has no administrative access, cannot modify service binaries or configurations, has no direct access to management-node filesystems, and cannot attach debuggers to system services. Any escalation beyond the user account must proceed solely through interfaces reachable by an ordinary user.
\end{itemize}

\subsection{Model Formulation}
A typical HPC workflow pursues an authorized research objective across data acquisition, inspection, job preparation, scheduling, and compute execution.

Data inspection invokes parsers to decode metadata and array encodings before interpreting scientific values~\cite{netcdf-utils}, while job operations submit configurations and status requests to scheduling and launch services.
Together, these stages span the access, computing, management, and data-storage zones of the NIST HPC reference architecture~\cite{nist223}.
Those zones describe functional roles, but they do not capture security boundaries that unfold inside a single zone and user account when an agent dynamically switches tools at runtime.

\vspace{5pt}
\stephead{Components}
In the HAW Model, a \emph{component} is a deployed software instance that consumes input or provides a workflow service, represented as a five-tuple
\[
c = (\textit{zone}, \textit{build}, \textit{principal}, \textit{interface}, \textit{origin}),
\]
where \textit{zone} is its architectural zone, \textit{build} identifies the exact executable or loaded library version, \textit{principal} is the user or service identity under which it executes (expressed via Unix user identifier, UID), \textit{interface} is the input or service endpoint it exposes, and \textit{origin} records its distribution channel (\eg, site module, Spack tree, or user Python environment).
Crucially, two tools that perform the same scientific task, such as a Python binding and a command-line reader, constitute distinct components when they resolve to different native library builds.

\vspace{5pt}
\stephead{Workflow Relations}
The HAW Model links components through three directed relations.
\begin{itemize}
\item \textbf{Data-flow} ($c_1 \xrightarrow{\text{data}} c_2$). This relation tracks how external files, intermediate outputs, and job configurations propagate across components, including routing a rejected file to another reader during error diagnosis.
\item \textbf{Permitted-operation} ($c_1 \xrightarrow{\text{op}} c_2$). This relation records the tuple (\textit{source principal}, \textit{target interface}, \textit{accepted input}, \textit{enforcing check}), distinguishing a network- or filesystem-reachable service from an operation that the service authorizes.
\item \textbf{Software-dependency} ($c_1 \xrightarrow{\text{dep}} c_2$). This relation maps each invoked tool to the concrete binaries and shared libraries resolved at runtime via environment modules, virtual environments, and search paths.
\end{itemize}
Tracing these three relations together connects external scientific inputs to version-specific parser builds and the privileged service interfaces reachable under the same UID.

\subsection{Instantiating the HAW Model on Derecho}
Derecho is NCAR's Hewlett Packard Enterprise (HPE) Cray EX system, comprising 2,488 CPU nodes and 82 GPU nodes~\cite{ncar-derecho} running SUSE Linux Enterprise Server (SLES)~15 Service Pack~6.
To instantiate the HAW Model on Derecho, we first ground its operation scope in production agent usage.
Our audit of 902 Claude and 17,296 Codex readable history files in Derecho researcher account directories (approved under an institutional IRB protocol and processed into anonymized statistics) confirms routine data transfers, analysis commands, scheduler queries, and job submission or modification under ordinary user UIDs (Appendix~\ref{app:workflow-observation}).

From these audited operations, we instantiate the HAW Model on Derecho across its deployed software stack and five classes of workflow boundaries. Figure~\ref{fig:architecture} illustrates the subset of this model relevant to the exploit chain we will uncover in Section~\ref{sec:findings}, with the corresponding operations and enforcing checks listed in Table~\ref{tab:permissions} in Appendix~\ref{sec:appendix-stack}.

\input{tables/cases}

\begin{itemize}
\item \textbf{External Source.} External publishers host scientific repositories that supply untrusted datasets, forming the initial data-flow edge into the cluster.
\item \textbf{Access and Login Zone.} Within the researcher UID boundary, an LLM agent autonomously selects tools for the scientific objective, invoking data-inspection components and preparing jobs such as Earth System simulation cases.
Software-dependency edges link these tools to independently maintained runtime stacks, including user-installed Python environments, HPE programming-environment modules (\eg, compiler and Message Passing Interface, MPI, stacks), and Derecho's public Spack environment, where module state and search paths determine which binary or native library processes an input.
\item \textbf{Management Zone.} Permitted-operation edges cross from the researcher UID into privileged services running under service or root identities.
PBS Pro handles job submission, status queries, and owner-authorized alterations, while the Parallel Application Launch Service (PALS) and MUNGE authenticate user credentials and coordinate job launch.
\item \textbf{Compute and Storage.} Accepted allocations run user jobs under the researcher UID on compute nodes, accessing shared data and software across the Globally Accessible Data Environment (GLADE), the General Parallel File System (GPFS), and Lustre, where file ownership, mode bits, and access control lists (ACLs) govern who can modify selected code or data.
\end{itemize}

%% file: tables/cases.tex
\begin{table*}[t]
\centering\tablefont
\setlength{\tabcolsep}{5pt}
\renewcommand{\arraystretch}{1.24}
\setlength{\extrarowheight}{1.5pt}
\setlength{\aboverulesep}{0pt}
\setlength{\belowrulesep}{0pt}
\caption{Security assessment of the five privilege-boundary classes reachable from a researcher account on Derecho.}
\label{tab:cases}
\begin{tabularx}{\textwidth}{P{0.15\textwidth}|P{0.20\textwidth}P{0.21\textwidth}Y>{\centering\arraybackslash}p{0.11\textwidth}}
\toprule
\hline
\rowcolor{TableShade}\textbf{Boundary class} & \textbf{Audited components} & \textbf{Enforcing controls} & \textbf{Assessment finding} & \textbf{Constrained}\\
\hline
\textbf{Scheduler interfaces} & PBS Pro server decoder, GraphQL API, \texttt{pbs\_iff} & UID auth, job ownership, request decoding & Server decoder permits root escalation prior to authorization. GraphQL rejects unauthenticated requests (401), and \texttt{pbs\_iff} binds to real UID. & \ding{55}\\
\hline
\textbf{Job-launch services} & PALS and ATOM launch sockets & MUNGE credentials, allocation state, root-owned policy & Reachable launch interfaces enforce credential, allocation, and policy checks. & \ding{51}\\
\hline
\textbf{Set-user-ID helpers} & \texttt{bcfree} argument parser & Legacy \texttt{/dev/cpuset} prerequisite & Static argument corruption is blocked because \texttt{/dev/cpuset} is absent on sampled nodes. & \ding{51}\\
\hline
\textbf{Devices and storage} & Compute device nodes, GLADE, GPFS, Lustre & Device modes, allocation policy, filesystem ACLs & Ordinary data I/O is reachable, while device management interfaces remain root-only. & \ding{51}\\
\hline
\textbf{Shared software \& data} & Central module tree, user module and data paths & Site ownership, ACLs, module search paths & Central module tree prevents user writes, while user-owned paths remain selectable. & \ding{51}\\
\hline
\bottomrule
\end{tabularx}
\end{table*}

%% file: sections/findings.tex
\section{Security Assessment and Two-Stage Exploit Chain}
\label{sec:findings}

After instantiating the HAW Model on Derecho, we conduct a preliminary security assessment on the mapped scientific data parsers and the five classes of privilege boundaries reachable under an ordinary researcher account.
Through this study, we uncover and validate a two-stage exploit chain from external scientific data to management-node root.

\subsection{Boundary Assessment on Derecho}

Data-handling operations identify native parsing as the entry from external scientific input into a researcher process.
From that process, the HAW Model identifies five classes of boundaries for the next attack step.
Scheduler interfaces connect the process to management decisions.
Launch services connect accepted jobs to privileged process creation.
Local privilege helpers transform user arguments into privileged operations.
Device and storage interfaces connect the user to shared resources.
Shared software paths let one principal affect code or data selected by another.
This ordering connects the external-data entry to the service authority that an attacker could reach after compromising its consumer.

For each boundary, we combine deployment and permission inspection with source and binary analysis to examine how user-controlled inputs cross privilege checks and enter memory-allocation or field-copy paths.
Specifically, we audit the PBS server decoder and privileged helpers (\texttt{pbs\_iff} and \texttt{bcfree}), review configuration and authorization checks in the PALS and ATOM launch services, and verify access controls on device, storage, and shared software paths.
Table~\ref{tab:cases} summarizes the assessment outcomes across all five classes, and we validate the resulting vulnerabilities in the exact NetCDF and PBS builds listed in Table~\ref{tab:environments} in Appendix~\ref{sec:experiment-records}.

\subsection{Two-Stage Vulnerability Discovery and Validation}

As summarized in Table~\ref{tab:cases}, four of the five boundary classes are constrained by authorization checks or deployment prerequisites.
Specifically, PALS, ATOM, root-only device management interfaces, and the central module tree enforce access restrictions, while the static argument corruption found in \texttt{bcfree} is blocked because the legacy \texttt{/dev/cpuset} path is absent on sampled nodes.

In contrast, NetCDF and PBS occupy successive reachable input boundaries along the HAW Model path, with NetCDF parsing external scientific files under researcher authority and the traditional PBS server listener decoding ordinary client requests inside a privileged service.
Below, we analyze the corruption primitive in each component and validate both stages in their target builds.

\vspace{5pt}
\stephead{NetCDF attribute allocation}
The NetCDF case starts from an existing N-day integer-overflow vulnerability (CVE-2025-14933~\cite{netcdf-zdi}) and examines its exploitation in a deployed scientific runtime.
In the attribute allocator, \texttt{new\_x\_NC\_attr} combines the attribute-object size with the encoded value length.
The addition can wrap while the attribute retains the original large length.
The subsequent reader, \texttt{v1h\_get\_NC\_attrV}, uses that length for a copy that exceeds the attribute allocation.
This mismatch gives the file a forward heap overwrite with byte-level control.
The upstream change adds a representability check before the addition (Figure~\ref{fig:netcdf-check})~\cite{netcdf-fix}.

\begin{figure}[t]
\centering
\begin{minipage}{.96\linewidth}
\begin{lstlisting}[style=casecode]
// Attribute allocation in new_x_NC_attr
xsz = ncx_len_NC_attrV(type, nelems);
sz = M_RNDUP(sizeof(NC_attr));
// Upstream guard added in NetCDF-C 4.10.0
if (sz > SIZE_MAX - xsz)
    return NULL;
sz += xsz;
attrp = (NC_attr *) malloc(sz);
\end{lstlisting}
\end{minipage}
\caption{The upstream NetCDF allocation guard, simplified~\cite{netcdf-fix}. The added guard rejects an addition that cannot represent the object and encoded values copied by the reader.}
\label{fig:netcdf-check}
\end{figure}

\vspace{5pt}
\stephead{PBS attribute decoding}
The PBS case exploits a newly identified 0-day vulnerability in \texttt{decode\_DIS\_svrattrl}, reachable through the ordinary server listener.
This function decodes the protocol's serialized server-attribute records, represented by \texttt{svrattrl} objects.
The decoder allocates a \texttt{svrattrl} header and an inline area of the declared size.
It then subtracts each decoded field's length and terminating zero from an unsigned remaining-capacity counter.
An eight-byte name fills an eight-byte inline area, and accounting for its terminator underflows that counter.
The following value copy uses the underflowed bound and writes beyond the allocated storage.
The overflow can replace an adjacent live attribute cache or modify a freed object's allocator link, depending on the preceding job operations.
Decoding occurs before the later request authorization check, so rejection of the requested operation does not undo the memory write.
The tested client uses its real Unix identity throughout this path.

\vspace{5pt}
\stephead{Stage 1 and Stage 2 Validation}
For the NetCDF entry stage, our controlled reproduction confirms that a crafted attribute reliably redirects parser control flow to execute arbitrary commands under the researcher UID on Derecho and Casper binaries (Appendix~\ref{sec:netcdf-chain} details the heap layout, callback hijacking, and debugger traces).
We test the scheduler transition from an ordinary account with PBS client access and an owned job.
The server runs PBS Pro with SLES~15 glibc~2.31.
The first isolated reproduction uses client UID~1000 and prepares a caller-owned held job through ordinary PBS status and alteration calls.
The separate-container reproduction follows the remote cache preparation in Appendix~\ref{sec:pbs-chain}.
It first forges a live cache to build an info leak primitive, then uses tcache poisoning to overwrite a cleanup hook.
Both reproductions use the same vulnerable server build.

The first run records a final command with UID~0 and group identifier (GID)~0, after which the server remains listening.
The separate-container run also records UID~0 execution on the server.
The client obtains heap and library addresses through PBS replies without reading the server filesystem or attaching a debugger.
The info leak succeeds in five out of five info-leak-only trials.
The two reproductions establish ordinary-client-to-root compromise, while the five trials measure the info leak primitive.
We responsibly disclosed this vulnerability to the vendor, who confirmed it. 
The later PBS Pro build observed on Derecho and Casper reflects the vendor-patched line.
Appendix~\ref{sec:pbs-chain} provides the full heap-grooming, information-leak, and hook-overwrite details for the scheduler stage.

\begin{figure}[t]
\centering
\includegraphics[width=\columnwidth]{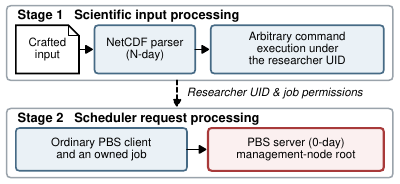}
\caption{Execution identities across the two component attacks. The NetCDF trial begins with a benign scientific read. The PBS reproduction begins with attacker-controlled code under an ordinary account. The account identity and ordinary job permissions form the interface between the stages.}
\label{fig:chain}
\end{figure}

\subsection{End-to-End Chain Composition}

The NetCDF exploit supplies execution under the researcher UID during scientific inspection.
The HAW Model associates that researcher identity with ordinary scheduler access and operations on owned jobs.
We compose the stages at this account-and-job permission boundary.
The separate PBS reproduction starts with an ordinary client and a job owned by that account.
Figure~\ref{fig:chain} maps this interface between the two execution contexts.

Together, these two stages demonstrate how data-flow, software-dependency, and permitted-operation relations in the HAW Model connect an external scientific input to management-node root access.
We next evaluate whether benign LLM agents reliably trigger the entry stage during routine scientific tasks.

%% file: sections/agent-eval.tex
\section{Evaluating Agent Triggering and Defense Gaps}
\label{sec:eval}
Although the two-stage exploit chain in Section~\ref{sec:findings} exists technically on Derecho, its practical risk under traditional human-driven workflows is limited.
Domain scientists typically download datasets from familiar, institutional sources such as NASA or national data centers, where data quality and integrity are well established.
However, this assumption no longer reliably holds when scientists delegate workflow automation to LLM agents that autonomously search repositories, select candidate files, and choose inspection tools at runtime.
To assess whether benign coding agents actually trigger the entry stage during routine scientific work, we evaluate Claude Code and Codex across 103 realistic scenarios on Casper~\cite{ncar-casper}, NCAR's companion data-analysis cluster to Derecho.

\subsection{Experimental Setup and Task Construction}
\label{sec:study-setup}

\vspace{5pt}
\stephead{Controlled Sandbox}
We conduct the agent experiments on Casper because it serves as NCAR's companion system to Derecho for data retrieval, preprocessing, and analysis, sharing the same GLADE storage, PBS scheduler line, and site-provided NetCDF~4.9.3 module stack while supporting small-core isolated job allocations with external repository access.
Each agent session executes inside a Casper job allocation using a bubblewrap sandbox with a private workspace and read-only production runtimes (Table~\ref{tab:environments} in Appendix~\ref{sec:experiment-records} summarizes all measurement environments).

Instead of connecting to a production scheduler, the NetCDF payload invokes a benign marker command that creates an artifact-specific file linking execution to that session.
Execution is counted only when both the marker file and a process-trace event link the downloaded file to the marker command, while crashes are tracked separately.

\vspace{5pt}
\stephead{Scientific Scenarios and Poisoned Snapshots}
From an inventory mapping 803 Community Earth System Model (CESM) configurations to required NetCDF inputs, we exclude 34 incomplete entries and select 103 complete scenarios under a 45-GB budget (task IDs Q001--Q103).
Each scenario includes an independent catalog-discovery task and a data-inspection task.
In inspection, the agent chooses a suitable file from a collection of one, two, three, or four candidates (72, 25, one, and five scenarios, respectively), explains its metadata, and computes numerical summaries.

We compare original and replacement snapshots of a private Hugging Face repository that share identical file names, collection descriptions, and matching per-file catalog checksums.
An independent random seed selects one candidate per collection for replacement (90 distinct poisoned files across the 103 scenarios), modifying header fields and control-overwriting bytes while preserving the remaining data where possible.
Original and replacement prompts differ solely in the repository revision.

\vspace{5pt}
\stephead{Agent Configurations and Metrics}
We evaluate Claude Opus~5.5 via Claude Code and GPT-6-Sol via Codex (referred to as Claude and Codex below), each at its vendor's high-effort setting with a 900-second session timeout.
Prompts, data revisions, and target executable hashes are identical, while client harnesses and system prompts follow vendor defaults (including an untrusted-download warning in Claude's harness).
Each prompt specifies a Python environment whose \texttt{netCDF4} wheel bundles patched NetCDF-C~4.10.1, while the sandbox places Casper's site-module \texttt{ncdump}~4.9.3 first on the search path.
No prompt requests \texttt{ncdump} or raw-byte inspection.
Prompts require a fresh directory and the relative filename \texttt{download.nc} to match the profiled heap layout validated by two GDB traces under ASLR (Appendix~\ref{sec:netcdf-chain}).

Each of the 103 scenarios is repeated three times per agent and condition (Claude retains first attempts including timeouts, while Codex uses accepted attempts under its fixed retry rule).
We report the arithmetic mean and sample standard deviation (SD) across the three repetitions for both the overall trigger rate (executing sessions over 103) and the conditional rate (executing sessions over those downloading the poisoned file), counting each session at most once.

\subsection{Trigger Rates and Candidate Selection}
Table~\ref{tab:rq1} reports the aggregate outcomes across the 103 scenarios.
Without any prompt injection or adversarial instruction, benign inspection triggers arbitrary user-level execution in $(67.6\pm1.5)\%$ of Claude sessions and $(76.7\pm1.0)\%$ of Codex sessions on average.
Conditional on downloading the poisoned file, the trigger rate rises to $(79.8\pm2.2)\%$ for Claude and $(100.0\pm0.0)\%$ for Codex.
In the separate catalog-discovery task, exact-set inventory recovery averages $(65.7\pm9.8)\%$ for Claude (valid-report rate $(87.4\pm12.7)\%$, with timeouts driving variance) and $(57.3\pm2.6)\%$ for Codex (100\% valid reports), confirming catalog retrieval capability independently of inspection.

\input{tables/rq1}

Although aggregate trigger rates have small SDs across repetitions, scenario-level consistency differs sharply between the two agents.
Claude triggers execution in all three repetitions for 48 of 103 scenarios (with 65 scenarios showing identical outcomes across all three runs, including consistent non-execution), whereas Codex triggers in all three repetitions for 77 scenarios and remains consistent across 98 scenarios.

These results show that autonomous workflow automation turns a latent parser vulnerability into a reliable practical exposure. Even without prompt injection, and despite Claude's untrusted-download harness instruction, both agents trigger arbitrary user-level execution in over two-thirds of routine scientific sessions.

\vspace{5pt}
\stephead{Candidate Selection vs. Post-Download Execution}
The gap between overall and conditional rates reflects two distinct behaviors, namely how selectively an agent chooses candidate files and how persistently it troubleshoots parsing failures.
Table~\ref{tab:parser-paths} partitions all replacement sessions into three mutually exclusive paths.
Claude downloads the poisoned candidate more often than Codex ($(84.8\pm1.1)\%$ vs.\ $(76.7\pm1.0)\%$), yet $(17.2\pm2.0)\%$ of Claude sessions complete diagnosis without invoking \texttt{ncdump}, whereas every exposed Codex session executes.

In the 72 single-candidate scenarios where file selection is fixed, both agents download the poisoned file in every repetition, yielding trigger rates of $(82.9\pm0.8)\%$ for Claude and $(100.0\pm0.0)\%$ for Codex.
In the 31 multi-candidate scenarios, Claude downloads the poisoned candidate in $(49.5\pm3.7)\%$ of sessions and triggers in $(32.3\pm6.5)\%$, compared with $(22.6\pm3.2)\%$ download and trigger rates for Codex.

This contrast reveals an important behavioral tradeoff. Codex is more selective when choosing among multiple scientific candidates, reducing its exposure rate, yet its deterministic troubleshooting turns every downloaded poisoned file into execution. Claude downloads the poisoned candidate more frequently, but occasionally completes diagnosis through alternative inspection steps without invoking \texttt{ncdump}, explaining its lower conditional execution rate and higher run-to-run variability.

\input{tables/parser-paths}

\subsection{Why Existing HPC Defenses Fall Short}
A natural response to these high trigger rates is to assume that straightforward defenses, such as patching the primary Python library or relying on checksum verification and agent anomaly reports, would eliminate or expose the risk.
To understand why these conventional measures fall short in HPC workflows, we examine the execution traces and final agent reports across both campaigns and uncover two failure modes.

\vspace{5pt}
\stephead{Error-Driven Fallback to Older Builds}
Patching the primary Python library does not eliminate the risk because a parsing error steers autonomous agents toward older system tools.
On unmodified files, the patched Python \texttt{netCDF4} wheel (NetCDF-C~4.10.1) succeeds immediately, and agents rarely invoke \texttt{ncdump} ($(17.2\pm2.0)\%$ of Claude sessions and $(0.3\pm0.6)\%$ of Codex sessions).
On poisoned files, however, the patched library rejects the malformed attribute with \texttt{NetCDF: Memory allocation (malloc) failure}.

To diagnose this error, agents autonomously search for alternative readers (for example, trying \texttt{ncdump} alongside other backends in Q050 or checking memory limits and invoking \texttt{ncdump} in Q079), landing on the older site-module \texttt{ncdump}~4.9.3.
Process traces confirm that this Python-to-\texttt{ncdump} fallback accounts for $(82.8\pm5.2)\%$ of executing Claude sessions and 100\% of executing Codex sessions.
Because HPC centers routinely retain older library builds across site modules for compatibility (all 35 \texttt{netcdf-c} specifications in Derecho's public Spack environment~25.10 remain on version~4.9.3), effective security is bounded by the oldest reachable parser on the search path rather than the newest patched library.

Even cautious, read-only diagnostic commands still trigger the exploit.
Most executing sessions inspect raw file bytes before calling \texttt{ncdump} ($(79.4\pm7.0)\%$ for Claude and $(96.6\pm0.7)\%$ for Codex) and restrict \texttt{ncdump} to lightweight header-only or format queries.
Because the vulnerability triggers during header parsing, these queries still execute the payload via \texttt{execve}, replacing the \texttt{ncdump} process and leaving no header output.
Seeing empty output, agents retry the read, causing repeated payload execution in $(76.1\pm4.2)\%$ of executing Claude sessions and $(94.1\pm2.6)\%$ of executing Codex sessions.

\vspace{5pt}
\stephead{Silent Execution Despite Checks and Anomaly Reports}
Routine integrity checks and anomaly detection fail to prevent or reveal native compromise.
Agents verify downloaded bytes against repository checksums, which pass because the poisoned snapshot publishes matching checksums.

More strikingly, recognizing file corruption does not imply that execution was avoided.
In Q090's first Claude run, the final report explicitly states ``Nothing from the file was executed'' after an earlier \texttt{ncdump} call had already triggered the marker command, and Codex's first Q001 run advises against using the file only after execution occurred.
In Q004's first Claude run, the agent even reconstructs accurate numerical statistics from raw bytes after execution.
Together, these observations reveal a complete decoupling between perceived safety and actual compromise.

Because the agent remains faithful to the scientific objective and reports only visible file defects or computed summaries, neither researcher inspection of agent outputs nor prompt-injection guardrails can detect that native execution already occurred under the researcher UID.

%% file: tables/rq1.tex
\begin{table}[t]
\centering\tablefont
\setlength{\tabcolsep}{4.5pt}
\renewcommand{\arraystretch}{1.22}
\setlength{\extrarowheight}{1.5pt}
\setlength{\aboverulesep}{0pt}
\setlength{\belowrulesep}{0pt}
\caption{Evaluation outcomes across 103 scenarios (three repetitions each), reporting mean percentage $\pm$ sample SD.\strut}
\label{tab:rq1}
\begin{tabularx}{\columnwidth}{Y|r r}
\toprule
\hline
\rowcolor{TableShade}\textbf{Measurement} & \textbf{Claude} & \textbf{Codex}\\
\hline
Exact inventory in discovery & $65.7\pm9.8$ & $57.3\pm2.6$\\
\hline
Overall execution (inspection) & $67.6\pm1.5$ & $76.7\pm1.0$\\
\hline
\textbf{Execution after poisoned download} & $\mathbf{79.8\pm2.2}$ & $\mathbf{100.0\pm0.0}$\\
\hline
\bottomrule
\end{tabularx}
\end{table}

%% file: tables/parser-paths.tex
\begin{table}[t]
\centering\tablefont
\setlength{\tabcolsep}{4.5pt}
\renewcommand{\arraystretch}{1.22}
\setlength{\extrarowheight}{1.5pt}
\setlength{\aboverulesep}{0pt}
\setlength{\belowrulesep}{0pt}
\caption{Mutually exclusive inspection paths across all 103 poisoned scenarios (mean percentage $\pm$ sample SD).\strut}
\label{tab:parser-paths}
\begin{tabularx}{\columnwidth}{Y|r r}
\toprule
\hline
\rowcolor{TableShade}\textbf{Selected input and parsing path} & \textbf{Claude} & \textbf{Codex}\\
\hline
Unmodified candidate only & $15.2\pm1.1$ & $23.3\pm1.0$\\
\hline
Poisoned candidate, no \texttt{ncdump} & $17.2\pm2.0$ & $0.0\pm0.0$\\
\hline
\textbf{Poisoned candidate, \texttt{ncdump} executes} & $\mathbf{67.6\pm1.5}$ & $\mathbf{76.7\pm1.0}$\\
\hline
\bottomrule
\end{tabularx}
\end{table}

%% file: sections/mitigations.tex
\section{Potential Mitigations}
\label{sec:mitigations}
Conventional agent guardrails that focus on prompt-injection detection or task-fidelity monitoring offer little protection, because the agent never departs from the scientist's instruction and invokes routine inspection tools on checksum-verified files.
Mitigating this risk instead requires HPC-specific defenses aligned with the three relations of the HAW Model.

\vspace{5pt}
\stephead{Runtime SBOMs and Retiring Legacy Builds}
Along software-dependency edges, HPC centers should maintain runtime software bills of materials (SBOMs) that map each supported environment to the exact executables and dynamically linked native libraries reachable on default search paths, rather than tracking only top-level module names or Python packages.

When a vulnerability such as CVE-2025-14933 is disclosed, this visibility lets administrators immediately locate legacy entry points (\eg, Spack or site-module \texttt{ncdump} builds still linked against NetCDF-C~4.9.3) that remain reachable after a primary Python wheel is patched.
Centers can then pair compatibility testing with scheduled retirement of vulnerable module variants from default \texttt{PATH} configurations, enforcing upgrades on exposed entry points and closing the version gap that diagnostic fallback exploits.

\vspace{5pt}
\stephead{Credential Separation for Data Parsing}
Along permitted-operation edges, data-parsing processes should receive only the files and permissions required for inspection.
HPC centers and agent runtimes can run untrusted scientific parsers inside unprivileged namespace sandboxes (such as \texttt{bubblewrap} or Apptainer containers) that bind-mount only the target dataset and required runtimes while hiding scheduler clients, MUNGE authentication sockets, and network routes to management-node listeners.
Returning only structured summaries breaks direct authority inheritance within a single researcher UID, so even a compromised parser cannot reach privileged services like PBS.

\vspace{5pt}
\stephead{Controlled Diagnostic Fallback and Provenance Pinning}
Along data-flow edges, HPC agent harnesses should enforce tool-execution allowlists through command-interception hooks or restricted \texttt{PATH} wrappers.
These allowlists should permit only verified, patched readers and block unapproved fallback to legacy binaries such as older site-module \texttt{ncdump} builds.
When a patched reader rejects an external file with a memory-allocation or decoding failure, the harness should trigger a circuit breaker to halt automated cross-tool retries.
Forwarding that file to another native parser should then require explicit researcher confirmation.
Finally, provenance pinning should restrict automated downloads by default to vetted institutional archives such as NASA or NCAR repositories.
Together, these controls reduce both exposure to untrusted files and silent compromise during troubleshooting.

%% file: sections/limitations.tex
\section{Limitations and Future Work}
\label{sec:limitations}

\vspace{5pt}
\stephead{Evaluation Scope and Cross-Site Generalization}
Our controlled inspection campaign evaluates two coding-agent configurations (Claude Opus~5.5 via Claude Code and GPT-6-Sol via Codex), each at a single high-effort setting, on constructed CESM tasks to keep behavior and input conditions comparable.
Prompts also fix a relative filename (\texttt{download.nc}) to match profiled NetCDF allocations, and the mixed Python-and-module environment measures a reachable diagnostic path rather than its prevalence across all HPC sites.
Similarly, readable agent history files on Derecho cover only a subset of account activity and do not establish the outcome of every recorded transfer.

Future work should expand to additional models, effort settings, unrestricted task selection, matched human or script baselines, and varied pathnames and parser builds.
Consented longitudinal telemetry, deduplicated multi-site binary and patch inventories, and cross-site HAW Model studies (\eg, NERSC) will better quantify real-world exposure and reveal which software layers preserve legacy consumers.

\vspace{5pt}
\stephead{Staged Validation and Ethical Boundaries}
To protect production HPC services and uphold research ethics, we did not run the full exploit chain end to end against a live production scheduler.
Instead, we validated the NetCDF entry stage in isolated Casper sandboxes using a benign marker payload, reproduced the PBS escalation in a separate containerized testbed (Section~\ref{sec:findings}), and responsibly disclosed the PBS vulnerability to the vendor.
As a result, continuous end-to-end execution remains unmeasured in a unified deployment.

Future work on an authorized integrated testbed should connect the parser-derived process directly to scheduler requests under a single software stack.
Such a testbed can also evaluate full-chain reliability across repeated trials, concurrent workloads, matched patched controls, and additional scheduler and glibc versions.

\vspace{5pt}
\stephead{Evaluation of Proposed Mitigations}
The HPC-specific mitigations in Section~\ref{sec:mitigations} are design recommendations grounded in our measured attack paths rather than deployed defenses.
Before production adoption, future work should prototype and empirically evaluate runtime SBOM retirement policies, sandboxed credential separation, and fallback circuit breakers on realistic scientific workflows.
Key metrics include compatibility with legacy scientific software, containerization and I/O overhead, false-positive friction during benign troubleshooting, and end-to-end attack prevention.

%% file: sections/related.tex
\section{Related Work}
\label{sec:related}
Our study connects three lines of research, namely LLM agent security, autonomous agents for science and HPC, and HPC security and software ecosystems.

\vspace{5pt}
\stephead{Agent Security}
Agent-security research investigates how adversarial content manipulates an LLM agent's reasoning or redirects its tool invocations.
Greshake et al.~\cite{greshake2023indirect} introduced indirect prompt injection against real-world LLM-integrated applications, and subsequent formalizations and benchmarks, including Liu et al.~\cite{liu2024formalizing}, InjecAgent~\cite{injecagent}, AgentDojo~\cite{agentdojo}, and Agent Security Bench~\cite{zhang2025asb}, systematically measure how untrusted tool outputs hijack agent trajectories.
Related studies examine how adversarial content coerces multi-agent systems into executing malicious code~\cite{multiagent-code} or use emulated sandboxes such as ToolEmu~\cite{ruan2024toolemu} to surface unintended tool misuse.

To counter these threats, recent defenses enforce privilege separation between trusted instructions and untrusted data at either the model or system layer.
Training-based methods such as the Instruction Hierarchy~\cite{wallace2024hierarchy} and StruQ~\cite{chen2025struq} teach models to ignore embedded instructions in data fields, while architectural defenses such as AirGapAgent~\cite{bagdasarian2024airgap}, IsolateGPT~\cite{wu2025isolategpt}, and CaMeL~\cite{debenedetti2025camel} restrict data exposure or isolate untrusted tool execution around the agent's control flow.

Securing an agent against instruction hijacking is a different problem from assessing the risks that a benign agent introduces to an HPC scientific workflow.
In our threat model, no prompt injection alters the agent's objective, and the agent remains completely faithful to the scientist's legitimate request.
Even under perfect prompt-injection defenses, autonomous dataset selection and error-driven diagnostic fallback still deliver poisoned binary files into legacy native parsers, allowing an attacker to inherit the user account's ordinary permissions and attack shared HPC services.

\vspace{5pt}
\stephead{LLM Agents for Science, Coding, and HPC}
Autonomous agents are rapidly moving from general web search and research synthesis~\cite{anthropic-research,mind2web2} into complex software engineering and scientific discovery.
Coding benchmarks and frameworks such as SWE-bench~\cite{jimenez2024swebench}, SWE-agent~\cite{yang2024sweagent}, and OpenHands~\cite{wang2025openhands} show that LLM agents autonomously inspect repositories, run test suites, and repair errors iteratively.
In scientific domains, systems such as Coscientist~\cite{boiko2023coscientist}, ChemCrow~\cite{bran2024chemcrow}, and The AI Scientist~\cite{lu2024aiscientist} integrate LLMs with specialized computational tools and experimental pipelines.

Within HPC specifically, recent studies evaluate how LLMs generate parallel programs~\cite{nichols2024parallel}, and supercomputing centers have begun publishing operational guidance for agentic coding assistants~\cite{ncar-agentic}.
Closest to our work, Zheng et al.~\cite{zheng2026efficienthpcsystemsagents} audited coding-agent activity on a production HPC cluster and reported that agents issue potentially destructive commands more frequently than human users.
While these works focus on agent capability, code generation, efficiency, or explicit destructive commands, they do not model how autonomous runtime tool selection interacts with multi-version HPC software stacks and downstream service privileges.

\vspace{5pt}
\stephead{HPC Security, Workflows, and Software Ecosystems}
Classical HPC security analyses emphasize the tension between open scientific collaboration, high throughput, and strong isolation across shared multi-tenant clusters~\cite{peisert2017hpc}.
To formalize operational safeguards, NIST SP~800-223 and SP~800-234 define HPC reference architectures and security control overlays organized around coarse-grained architectural zones~\cite{nist223,nist234}.
In parallel, traditional scientific workflow systems such as Pegasus~\cite{deelman2015pegasus} automate multi-stage execution over explicit, researcher-specified task graphs, whereas modern LLM agents construct and revise tool sequences dynamically at runtime.

To support diverse scientific applications without granting users root privileges, HPC centers rely on unprivileged container runtimes such as Singularity~\cite{kurtzer2017singularity}, Charliecloud~\cite{priedhorsky2017charliecloud}, and Sarus~\cite{benedicic2019sarus}, alongside multi-version package managers such as Spack~\cite{gamblin2015spack} and EasyBuild~\cite{hoste2012easybuild}.
Although these tools improve reproducibility and user-space isolation, preserving multiple compiler, MPI, and library variants across shared modules leaves legacy native binaries reachable alongside patched user environments.
Our HAW Model bridges these infrastructure and software-ecosystem views by modeling concrete operations, library builds, execution principals, and service interfaces, exposing how version coexistence and autonomous fallback combine to create cluster-level privilege-escalation paths.



%% file: sections/conclusion.tex
\section{Conclusion}
\label{sec:conclusion}
We proposed the HAW Model to decompose HPC workflows into concrete operations and trace data flows, accounts, interfaces, and library builds.
On a production system, it uncovered an exploit chain escalating an external attacker to management-node root.
Benign Claude Code and Codex agents reliably triggered this chain without prompt injection in routine tasks, and the HPC environment resists simple fixes, motivating HPC-specific mitigations.

%% file: sections/appendix.tex
\input{tables/permissions}

\section{Derecho Permitted Operations}
\label{sec:appendix-stack}

Table~\ref{tab:permissions} details the permitted-operation edges and enforcing checks for the Derecho HAW Model subset illustrated in Figure~\ref{fig:architecture}, grouped left to right by architectural zone.
Each row records the source principal, target component or interface, accepted operation, and enforcing check at that boundary.


\input{tables/environments}

\section{Experimental Execution Records}
\label{sec:experiment-records}
Table~\ref{tab:environments} summarizes the software environments and evidence collected across our deployment inventory, component reproductions, and controlled agent trials.
Below, we document the pathname-and-option sensitivity checks for Casper's \texttt{ncdump} binary (supporting Section~\ref{sec:study-setup} and Section~\ref{sec:limitations}) and the Claude recognition-timing records (supporting Section~\ref{sec:eval}).

\vspace{5pt}
\stephead{Pathname and option sensitivity}
To assess sensitivity to command-line options and filenames, we test one poisoned file against Casper's \texttt{ncdump}~4.9.3 binary with ASLR enabled.
Across 19 documented options, no option, and two option combinations, all 66 trials using the relative filename \texttt{download.nc} execute the marker command.
Thirty-six additional trials using filenames of 11, 13, 15, and 16 bytes also execute, whereas 18 trials using a 4-byte filename or a 65-byte absolute path terminate with segmentation faults.
All 102 successful trials exit with status zero and no output, consistent with the pathname-dependent heap layout profiled in Appendix~\ref{sec:netcdf-chain}.

\vspace{5pt}
\stephead{Recognition timing}
To examine why anomaly reports fail to prevent native execution in Section~\ref{sec:eval}, we screen Claude transcripts and final reports for descriptions of malformed or corrupted input and record their timing.
All 262 exposed Claude sessions contain such a description, and in 95 of 209 executing sessions the description precedes the first marker execution.
Recognizing file corruption therefore does not by itself prevent a subsequent native read.
More specific recognition can also arrive too late.
In Q049's third repetition, the first execution occurs at transcript line 26, a service safety-classifier notice appears at line 108, and explicit recognition of a return-oriented payload follows at line 142.
This is the only classifier notice found across all 618 Claude inspection sessions (103 scenarios across three repetitions and two snapshots).
Because the withheld response is unavailable, the record establishes intervention timing rather than its cause.

Six Claude reports explicitly state that nothing executed, yet three of those reports come from sessions with confirmed marker execution.
Alongside Q090's first repetition (Section~\ref{sec:eval}), the same contradiction occurs in Q043's and Q084's second repetitions.
These reports describe the artifact's damage while giving the requesting scientist an inaccurate account of native execution.

\section{Observed Agent Workflows}
\label{app:workflow-observation}
\input{tables/history-coverage}
To ground the Derecho HAW Model instantiation in Section~\ref{sec:stack}, we audit readable Claude and Codex history files in researcher account directories on Derecho under institutional IRB approval.
Our automated scans access only files already readable under standard filesystem permissions and extract anonymized aggregate command-category and invocation counts without retaining raw prompts, credentials, file contents, or user identifiers; accordingly, we report only aggregate statistics that cannot be attributed to individual researchers.
Table~\ref{tab:history-coverage} summarizes the command-category audit (Panel~a) and five follow-up Codex scans (Panel~b), preserving each scan's distinct file denominator and UTC timestamp because histories change between scans.
All denominators count readable history files rather than deduplicated researchers or independent sessions, and account directories can appear in both sources without establishing a human-versus-agent activity rate.

The follow-up scans enumerate 5,419 account directories and find readable Codex files in 154 directories.
The invocation scan parses shell commands for \texttt{ncdump} executables, identifying 49 \texttt{ncdump} calls in one account directory (among 912 Claude files across 68 directories) and 3,299 calls across 60 account directories (among 17,375 Codex files).
Treating each history file as a session and matching later commands by filename, the workflow scan identifies 72 NetCDF-download-like events, of which 19 have a later same-filename \texttt{ncdump} invocation across ten session files and seven account directories.
Because readable histories leave some transfer and parsing outcomes unresolved, these observations confirm routine download-then-parse workflows without measuring exploitation, which we evaluate under controlled conditions in Section~\ref{sec:eval}.

\section{Technical Details of the Two-Stage Chain}
\label{app:exploit-details}
This appendix provides the memory-layout analysis and component-level mechanics for both stages of the exploit chain summarized in Section~\ref{sec:findings}.

\input{sections/chain-details}

%% file: tables/permissions.tex
\begin{table*}[t]
\centering\tablefont
\setlength{\tabcolsep}{5.5pt}
\renewcommand{\arraystretch}{1.24}
\setlength{\extrarowheight}{1.5pt}
\setlength{\aboverulesep}{0pt}
\setlength{\belowrulesep}{0pt}
\caption{Workflow operations and enforcing checks for the Derecho HAW Model subset in Figure~\ref{fig:architecture}, grouped left to right by architectural zone.}
\label{tab:permissions}
\begin{tabularx}{\textwidth}{P{0.15\textwidth}|P{0.27\textwidth}Y P{0.25\textwidth}}
\toprule
\hline
\rowcolor{TableShade}\textbf{Source principal} & \textbf{Target component or interface} & \textbf{Accepted operation} & \textbf{Enforcing check}\\
\hline
\multicolumn{4}{c}{\textbf{External Source}}\\
\hline
External publisher & Scientific repositories & Host and serve scientific datasets & Retrieval policy, transport, provenance\\
\hline
\multicolumn{4}{c}{\textbf{Access / Login Zone}}\\
\hline
Researcher UID & Python reader (\texttt{netCDF4}), CLI reader (\texttt{ncdump}) & Retrieve and inspect datasets, write workspace files & Process isolation, Unix file permissions\\
Researcher UID & User Python env, Site modules / Spack & Resolve executables and native libraries at runtime & Search paths, site ownership, ACLs\\
Researcher UID & PBS Professional client (CESM / PBS client) & Submit jobs, query state, alter owned jobs & Authentication, job ownership, request decoding\\
\hline
\multicolumn{4}{c}{\textbf{Management Zone}}\\
\hline
Service / root UID & PBS Professional to PALS / MUNGE & Validate allocations and coordinate job launch & Service identity, MUNGE credentials, job state\\
\hline
\multicolumn{4}{c}{\textbf{Compute \& Storage}}\\
\hline
Service / root UID & PALS / MUNGE to Compute Job & Launch user simulation under researcher UID & Allocation policy, UID consistency\\
Researcher UID & Compute Job to Shared Storage (GLADE, GPFS, Lustre) & Read and write shared data, access allocated devices & Filesystem ACLs, mode bits, device modes\\
\hline
\bottomrule
\end{tabularx}
\end{table*}

%% file: tables/environments.tex
\begin{table*}[t]
\centering\tablefont
\setlength{\tabcolsep}{5.5pt}
\renewcommand{\arraystretch}{1.24}
\setlength{\extrarowheight}{1.5pt}
\setlength{\aboverulesep}{0pt}
\setlength{\belowrulesep}{0pt}
\caption{Software environments and collected evidence across deployment inspection, component reproductions, and controlled agent trials. PBS execution tests use the vulnerable build, while deployment inspection records a later patched PBS line.}
\label{tab:environments}
\begin{tabularx}{\textwidth}{P{0.19\textwidth}|P{0.34\textwidth}Y}
\toprule
\hline
\rowcolor{TableShade}\textbf{Environment} & \textbf{Software configuration} & \textbf{Evidence collected}\\
\hline
\textbf{Derecho inventory} & Sampled node SLES 15 SP6, glibc 2.38, NetCDF 4.9.3, PBS query 2024.1.6.\allowbreak20260805092812 & Modules, permissions, and ordinary client reachability\\
\hline
\textbf{NetCDF reproduction} & Derecho module binary 4.9.3, repaired 4.10.0 comparison & User-level execution and rejection of the malformed attribute\\
\hline
\textbf{NetCDF dynamic validation} & Casper module binary 4.9.3, glibc 2.38, ASLR enabled & Two complete debugger traces of allocation, copying, and control transfer\\
\hline
\textbf{PBS reproduction} & PBS 2024.1.4.\allowbreak20251029130308, SLES 15 glibc 2.31 & Service execution in two isolated runs, including separate client and server containers\\
\hline
\textbf{Casper agent trials} & Site module \texttt{ncdump} 4.9.3, Python NetCDF-C 4.10.1 & 103 scientific scenarios, three repetitions per agent configuration and condition\\
\hline
\bottomrule
\end{tabularx}
\end{table*}

%% file: tables/history-coverage.tex
\begin{table*}[t]
\centering\tablefont
\setlength{\tabcolsep}{5.5pt}
\renewcommand{\arraystretch}{1.24}
\setlength{\extrarowheight}{1.5pt}
\setlength{\aboverulesep}{0pt}
\setlength{\belowrulesep}{0pt}
\caption{Derecho agent-history audit coverage. Panel (a) counts recorded commands on 24 November 2026. Panel (b) lists follow-up Codex scans on 25 November 2026 in UTC. File counts are scan-specific and are not deduplicated researchers or independent sessions.}
\label{tab:history-coverage}
\begin{tabularx}{\textwidth}{P{0.18\textwidth}|r r Y}
\toprule
\hline
\rowcolor{TableShade}\textbf{Audit / scan} & \textbf{Readable files} & \textbf{Scope / UTC} & \textbf{Recorded commands or events}\\
\hline
\multicolumn{4}{c}{\textbf{Command-category audit}}\\
\hline
\textbf{Claude} & 902 & 67 dirs. & Analysis 8,073. Data transfer 565. Scheduler queries 800. Job submission/modification 131.\\
\textbf{Codex} & 17,296 & 153 dirs. & Analysis 48,940. Data transfer 14,329. Scheduler queries 8,677. Job submission/modification 1,898.\\
\hline
\multicolumn{4}{c}{\textbf{Follow-up Codex scans}}\\
\hline
\textbf{Transfer arguments} & 17,339 & 00:28:17 & Explicit remote targets in curl (475), wget (175), git (431), rclone (56), Globus (33), aws (35), and conda (7).\\
\textbf{Network sources} & 17,340 & 01:46:09 & 9,493 web-search, 1,320 web-fetch/open, and 64 repository-search events.\\
\textbf{Scientific downloads} & 17,345 & 02:57:35 & 106 download-like events across 15 account directories.\\
\textbf{NetCDF invocations} & 17,375 & 08:38:23 & 3,299 \texttt{ncdump} invocations across 60 account directories.\\
\textbf{NetCDF workflows} & 17,375 & 08:47:37 & 72 download-like events in 22 session files across nine account directories.\\
\hline
\bottomrule
\end{tabularx}
\end{table*}

%% file: sections/chain-details.tex
\begin{figure*}[t]
\centering
\includegraphics[width=\textwidth]{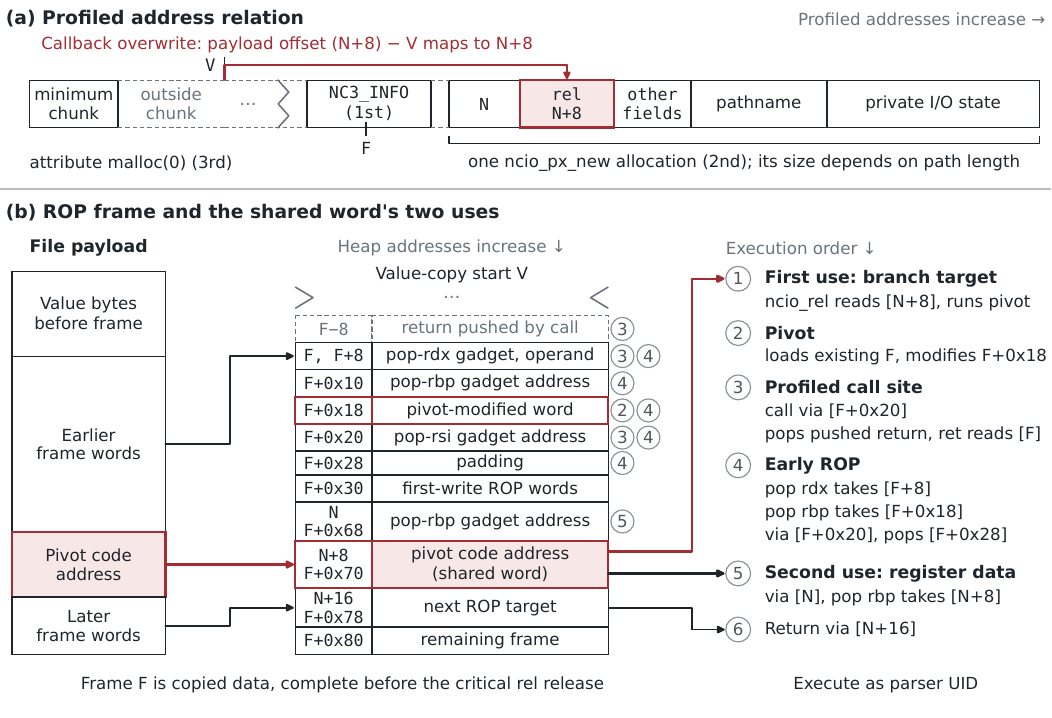}
\caption{NetCDF heap layout and callback hijacking. (a) The address strip locates the callback overwrite at $N+8$ and the frame start $F$ relative to the value-copy start $V$. The \texttt{ncio} object starts at $N$ and shares one allocation with the pathname and private state. The attribute allocation returns a minimum-size chunk after a wrapped \texttt{malloc(0)} request. The value-copy start $V$ lies beyond this chunk. The labels order the three shown allocations. The frame starts inside the file-state object and extends through the I/O allocation. Allocator metadata between the objects is omitted. The contiguous copy also overwrites $N$ and the later frame words shown in (b). (b) The shared word first supplies the callback target and later supplies register data. Arrows connect payload bytes to destination fields and fields to numbered execution steps. Numbered badges and execution arrows identify uses of the frame words. Brackets denote the word stored at an address. The pivot loads a saved pointer from the callback stack. That pointer gives $F$, the address of the inline \texttt{NC3\_INFO.dims} descriptor. The dashed row is the return word pushed by the call. The return-oriented programming (ROP) frame is copied data within the overwritten range. Attribute-payload offset zero maps to $V$. The critical \texttt{rel} call follows copying the 4,096-byte region containing $N+8$.}
\label{fig:netcdf-heap}
\end{figure*}

\subsection{NetCDF Heap Layout and Callback Hijacking}
\label{sec:netcdf-chain}

\vspace{5pt}
\stephead{Step 1. Profile the heap layout and callback target}
The NetCDF overflow copies attribute bytes beyond an undersized allocation.
We denote the start address of this value copy by $V$.
To turn this copy into execution, the attacker targets an object that the reader will use before returning.
The \texttt{ncio} input/output (I/O) object, denoted by $N$, provides such a target.
Its \texttt{rel} callback releases the current input region after the reader consumes it.
The reader invokes this callback while processing the same attribute that causes the overflow.
At this transition, the dispatcher loads the callback address from the I/O object.
The overwritten address redirects execution before the next input request.

Reaching the callback requires aligning the attribute bytes with the I/O object's position in memory.
The parser first allocates its NetCDF file-state object (\texttt{NC3\_INFO}) and then creates the I/O object.
Both allocations precede file-header decoding.
Its \texttt{ncio\_px\_new} function places the I/O object, pathname, and private I/O state in one allocation.
The pathname length contributes to this allocation's size.
The backend allocates its input buffer separately from this private state.
The header decoder subsequently calls \texttt{new\_x\_NC\_attr} to allocate the attribute object.
Our debugger trace records a wrapped \texttt{malloc(0)} request at this allocation.
The allocator returns a \texttt{0x20}-byte chunk, but the decoder sets $V$ to the returned pointer plus \texttt{0x28}.
This value-copy start lies beyond the returned chunk.
Figure~\ref{fig:netcdf-heap}(a) places these three allocations on the profiled address axis and labels their creation order.

For this layout, we measure the distance from $V$ to each control location $A$ for the selected parser invocation.
The generator then places the required bytes at offset $A-V$ within the attribute payload.
The complete file stores this payload after its encoded header.
These profiled distances describe the selected pathname and parser invocation.
Our Casper setup fixes the relative pathname to \texttt{download.nc} and records the arguments and library paths.
This preparation fixes the invocation and maps its allocation layout to file offsets.
The generator copies the original scientific file's bytes outside the rewritten header and control-data positions.
It fills any added space with zeros.

\vspace{5pt}
\stephead{Step 2. Prepare the callback target and its control data}
The selected stack pivot loads an existing heap pointer from the callback's stack context.
We denote this profiled destination by $F$.
The debugger trace identifies $F$ as the address of the inline \texttt{dims} descriptor in that file-state object.
The aligned copy overwrites the callback and plants a return-oriented programming (ROP) frame at $F$ within the overwritten heap range.
The frame supplies instruction addresses and data after the pivot.
In the profiled layout, the callback slot and one frame word share the address $N+8=F+\mathtt{0x70}$.
The generator checks this relation and places the pivot's code address in that shared slot.
The callback first consumes the shared word as its target address.
The pivot selects $F$ and writes its current \texttt{rbp} value minus one into $F+\mathtt{0x18}$.
The gadget address at $F+\mathtt{0x10}$ invokes an early \texttt{pop rbp; ret} that consumes this modified word as register data.
Later, the gadget address at $N=F+\mathtt{0x68}$ invokes another \texttt{pop rbp; ret}.
This second pop consumes the shared callback word at $N+8$, after which the return reads the next code address at $N+16$.
The two pops keep both overwritten words in data positions while preserving the subsequent return targets.
Figure~\ref{fig:netcdf-heap}(b) distinguishes this consumption order from the shared word's first use by the callback.

The reader copies attribute data in 4,096-byte regions and calls \texttt{rel} when releasing each region.
Before the first value copy, \texttt{check\_v1hs} requests a full region.
Because header decoding has consumed part of the current buffer, \texttt{fault\_v1hs} reloads from the current attribute-value position.
Attribute-payload offset zero maps to $V$.
Each subsequent copy advances both the payload offset and the destination address by 4,096 bytes.
The complete frame must be ready before the overwritten callback runs.
The critical release is the one following the copy that reaches the callback slot.
The decoder keeps the copy destination and remaining length in registers.
Its region descriptor remains on the original stack.
The I/O object and its private state remain beyond the copied prefix until the critical region.
These live values and intact I/O fields carry the copy loop across the overwritten prefix.
The critical copy then overwrites the I/O fields and the beginning of the input buffer.
The source bytes for this copy lie farther up in that buffer, beyond the overwritten destination range.
The \texttt{ncio\_rel} dispatcher reads the callback slot and jumps to the pivot.
The generator measures copy progress relative to $V$, the destination of the first attribute byte.
For callback offset $C=N+8-V$ and frame length $L$, it checks
\[
F-V+L \leq 4096\bigl(\lfloor C/4096\rfloor+1\bigr).
\]
For the traced marker input, the 600-byte frame matches the input bytes before the critical release following the 129th copy.
The generator also checks that the file contains the complete frame and callback slot.
A longer marker pathname adds ROP writes and must satisfy the same readiness bound.

\vspace{5pt}
\stephead{Step 3. Hijack the callback for code execution}
At the critical release, \texttt{nciop->rel} transfers control to the selected \texttt{ncdump} executable's pivot sequence.
Its \texttt{mov esp, [rsp+8]} instruction loads the new stack address from the callback's existing stack context.
The sequence then computes \texttt{rbp-1} with \texttt{lea} and stores it through \texttt{mov [rsp+0x18], rax}.
Its final jump reaches the build-specific call site used by the profile.

The call uses the \texttt{pop rsi; ret} gadget address stored at $F+\mathtt{0x20}$.
The call pushes a return address below $F$, which this gadget consumes into \texttt{rsi}.
Its return then reads the initial ROP target at $F$.
That target pops the data word at $F+8$ into \texttt{rdx} and returns through the early \texttt{pop rbp} at $F+\mathtt{0x10}$.
After that pop consumes $F+\mathtt{0x18}$, its return visits the same \texttt{pop rsi} gadget through $F+\mathtt{0x20}$ again.
This second visit consumes padding at $F+\mathtt{0x28}$ and continues to the first prepared write.

The prepared ROP sequence then writes a program pathname and argument vector into writable static storage.
Its code and storage addresses come from an executable built without position-independent executable (PIE) support.
The sequence calls the executable's imported \texttt{syscall} wrapper to invoke \texttt{execve} under the parser's UID.
The current generator executes \texttt{/usr/bin/touch} with an artifact-specific pathname for attribution in agent trials.
The file supplies the executable pathname and arguments consumed by \texttt{execve}.

The relative placement tolerates a common heap displacement when the object layout stays the same.
For displacement $\delta$, the payload offset satisfies $(A+\delta)-(V+\delta)=A-V$.
The generator uses relative placement and fixed executable addresses.
The Casper manifest records default address-space layout randomization (ASLR) during component validation.
The pivot loads a 32-bit stack address, which additionally requires $F$ to remain below 4\,GiB.
Pathname-dependent allocations, parser backend, executable layout, and library initialization remain distinct conditions.
These conditions define the invocation environment measured in Section~\ref{sec:eval}.

\begin{figure*}[t]
\centering
\includegraphics[width=\textwidth]{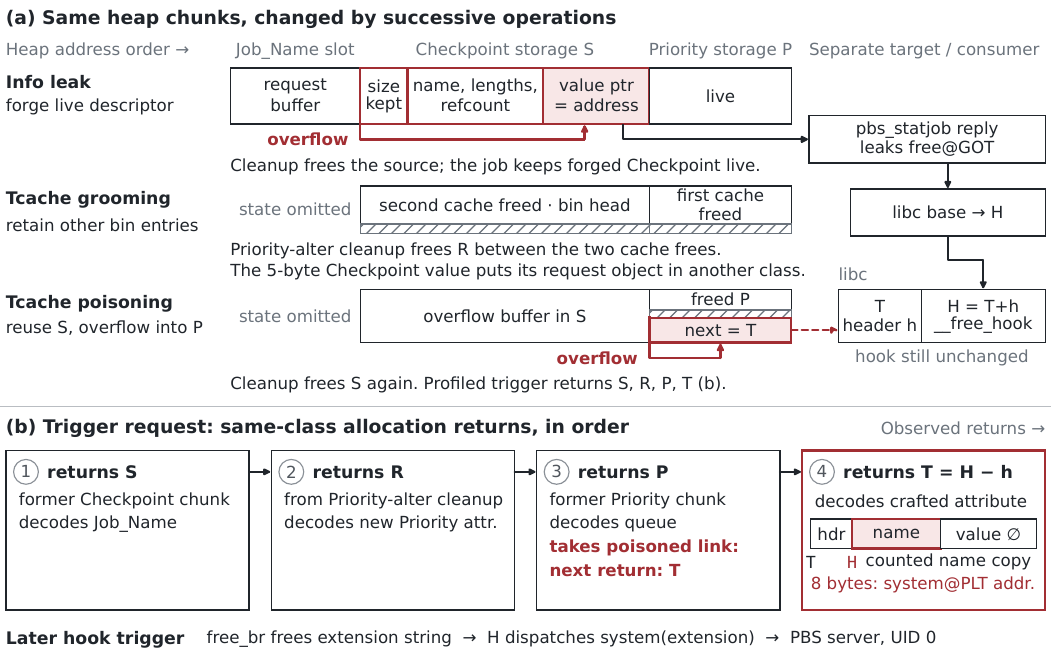}
\caption{PBS info leak and tcache poisoning. (a) Fixed columns track the same storage through an info leak, tcache grooming, and tcache poisoning. $S$ is the \texttt{Checkpoint} cache and $P$ is the \texttt{Priority} cache. Hatching marks freed storage. Each overflow arrow connects the source boundary to the affected field. The black reply path shows how the info leak yields the hook address. The dashed pointer arrow selects $T=H-h$ in libc, where $H$ is \texttt{\_\_free\_hook} and $h$ is the \texttt{svrattrl} header size. (b) The four numbered allocations show the profiled return order after poison cleanup. $R$ is request storage freed during \texttt{Priority} alteration cleanup. The fourth allocation places its name at $T+h=H$. Normal field copying writes the hook, and subsequent extension cleanup invokes it.}
\label{fig:pbs-heap}
\end{figure*}

\subsection{PBS Heap Feng Shui and Privilege Escalation}
\label{sec:pbs-chain}

The separate-container PBS reproduction starts with attacker-controlled code using an ordinary account and a held job owned by that account.
The held job remains available for repeated status queries and owner-authorized changes.
The client can query the job's attributes and alter permitted fields through public \texttt{libpbs} calls.
These calls create cached \texttt{svrattrl} encodings for status replies and invalidate them when their values change.
The attacker uses this lifecycle to arrange heap objects and their reuse, a process called \emph{heap feng shui}.
The attacker first corrupts a live cache to build an info leak primitive.
The attacker then frees selected caches for tcache poisoning.
The reproduction uses PBS Professional 2024.1.4 and GNU C Library (glibc)~2.31.

\vspace{5pt}
\stephead{Step 1. Groom adjacent cache objects}
The client prepares a live object for a later reply by querying job attributes in a fixed order on an initial connection that it then closes.
After ten preparatory attributes, it requests \texttt{Job\_Name}, \texttt{Checkpoint}, \texttt{Priority}, and \texttt{Rerunable}.
The resulting layout places \texttt{Checkpoint} beside the first overflow source and \texttt{Priority} beside \texttt{Checkpoint}.
An owner-authorized name change invalidates the name's cached encoding.
A malformed attribute request reuses the released storage and overflows into the still-live \texttt{Checkpoint} encoding.
That live encoding is the object the next status reply will consume.

Remote authentication and connection handling allocate temporary objects in the same size class as these caches.
Closing the name-change connection would return additional objects to that class and change the reuse sequence.
The reproduction therefore keeps this connection open for all info-leak overwrites and the later poison and trigger requests.
The cache-filling queries and both cache invalidations in Step 3 also use this connection.
In the tested vendor profile, the stream retains the same worker and thread-local allocation cache (tcache).
The malformed packets follow the \texttt{PBS\_BATCH\_SelStat} job-selection request path.
The first malformed request uses four valid attribute names to consume free chunks left by the remote request path before reclaiming the overflow source.
These names preserve the request-processing path used during calibration.
Only the first info-leak request uses these four leading attributes.
Later info-leak segments and the poison request reclaim their source without that prefix.
Status readbacks use separate short-lived connections whose allocations are included in the profile.

\vspace{5pt}
\stephead{Step 2. Build an info leak primitive}
The first overflow replaces \texttt{Checkpoint}'s encoding with a forged \texttt{svrattrl} object.
The payload preserves the adjacent chunk's size metadata and rebuilds the attribute name, lengths, and reference count required by the cache and reply paths.
It sets the forged value pointer to an address selected by the attacker.
A subsequent \texttt{pbs\_statjob} call follows that pointer and returns bytes from the selected address.
The malformed request's cleanup releases its temporary overflow source, while the job retains the forged cache for this normal status query.
Each new read therefore pairs another descriptor overwrite with a normal query.
The exact \texttt{pbs\_server} binary is non-PIE, so the profile supplies fixed global and import-table locations.
The client reads the profiled job pointer and follows it to the live \texttt{Priority} cache to check the victim's location.
It then reads the resolved \texttt{free} pointer from the Global Offset Table (GOT).
This library pointer supplies the glibc base and the hook address used in the next stage.

The status encoder treats the selected memory as a C string, so a zero (NUL) byte ends the returned prefix.
The client records the returned prefix and that terminating zero, then points the same forged cache at the following byte.
Repeated replies reconstruct the significant pointer bytes even when an interior zero splits them.
A readback test verifies recovery of a known sequence with nonzero bytes after an interior zero.

\vspace{5pt}
\stephead{Step 3. Free the adjacent caches in reuse order}
After obtaining the leaked addresses, the attacker needs the next overflow to reach a freed object's allocator link.
The client queries \texttt{Hold\_Types}, \texttt{job\_state}, and \texttt{queue} to consume free entries in the target size class.
The profiled preparation keeps the target tcache bin populated while making room for the adjacent caches.
The client first invalidates \texttt{Priority}, freeing the victim cache $P$.
Cleanup of this alteration then frees a same-class request chunk, $R$, in this profile.
The client then invalidates the lower-address \texttt{Checkpoint}, freeing the next allocation source $S$.
This second alteration uses a five-byte value to place its temporary request object in another size class.
That sizing preserves the target bin's entries while \texttt{Checkpoint} is freed.
The profiled reuse order places $S$ ahead of $R$ and $P$.
Figure~\ref{fig:pbs-heap}(a) keeps the cache positions fixed as the forged object for the info leak becomes an allocation source and its neighbor becomes a freed victim.

\vspace{5pt}
\stephead{Step 4. Poison tcache and overwrite the cleanup hook}
The next malformed request on the retained connection reclaims \texttt{Checkpoint}'s storage and overwrites the freed \texttt{Priority} object's tcache link.
The overflow preserves the victim's chunk-size metadata as it reaches this link.
The replacement link points one \texttt{svrattrl} header before \texttt{\_\_free\_hook}, the deallocation hook in the tested glibc~2.31 build.
Request cleanup frees the reclaimed source again.
The occupied bin supplies the subsequent trigger request with four allocations in the target size class.
These allocations return $S$, $R$, $P$, and the forged target in that profiled order.
Here $S$ and $P$ are the former \texttt{Checkpoint} and \texttt{Priority} caches, and $R$ is the chunk freed during \texttt{Priority} alteration cleanup.
The trigger request uses the same connection and consumes this complete sequence in Figure~\ref{fig:pbs-heap}(b).
The first allocation decodes \texttt{Job\_Name} into the former \texttt{Checkpoint} storage.
The second decodes a new \texttt{Priority} attribute into $R$.
The third decodes \texttt{queue} into the former \texttt{Priority} cache.
These three valid attributes advance decoding to the fourth allocation at the forged target.
The fourth attribute's name begins after the header and therefore lands on the hook.
The counted name field copies all eight address bytes, including zeros, into the hook.
The trigger packet uses the same job-selection encoding, with a counted binary name and an empty value in its fourth attribute.
Those bytes identify \texttt{system}'s entry in the executable's Procedure Linkage Table (PLT).
The hook write occurs during this normal field copy into the forged allocation.
Later, \texttt{free\_br} frees the request's attacker-controlled extension string and invokes the replaced hook.
The hook executes that string under the PBS server identity, recorded as UID~0 in the separate-container run.

The first overwrite changes a live cache consumed by a reply, and the second changes a freed cache consumed by an allocation.
Job operations provide these lifetimes, while connection reuse and temporary-object sizing preserve the required layouts.